\documentclass[aps,showpacs,showkeys,superscriptaddress,preprintnumbers,notitlepage]{revtex4-1}
\usepackage{amsfonts}
\usepackage{amssymb}
\usepackage{amsmath}
\usepackage{epsfig}
\usepackage{float}
\usepackage{subfig}
\usepackage{array}
\usepackage{mathrsfs}
\usepackage{multirow}
\usepackage[utf8]{inputenc}
\allowdisplaybreaks
\newcommand{\Ceff}{C_{\rm eff}}
\newcommand{\dd}{\mathrm{d}}
\newcommand{\rph}{r_{\rm ph}}
\begin{document}

\title{Universal Thermodynamic Topology, Quasinormal Modes and Grey-Body Factors for a Class of Lorentz-Violating and Nonlinear-Electrodynamics Black Holes}

\author{S. Alshammari}
\email{saleh.alshammari@uoh.edu.sa} 
\affiliation{Department of Mathematics, College of Science, University of Ha'il, Ha'il 2440, Saudi Arabia}

\author{M. Alshammari}
\email{dar.alshammari@uoh.edu.sa} 
\affiliation{Department of Mathematics, College of Science, University of Ha'il, Ha'il 2440, Saudi Arabia}

\author{M. Rizwan}
\email{mrizwan.math@gmail.com}
\thanks{Corresponding author.}
\affiliation{Department of Mathematics, University of Management and Technology, Johar Town Campus, Lahore 54782, Pakistan}

\author{Y.  Jawarneh}
\email{y.jawarneh@uoh.edu.sa} 
\affiliation{Department of Mathematics, College of Science, University of Ha'il, Ha'il 2440, Saudi Arabia}

\author{H. Asad}
\email{hamnaasad2596@gmail.com}
\affiliation{ Institute of Energy \& Environmental Engineering, University of the Punjab, Lahore, Pakistan }


\begin{abstract}
Charged black holes in Kalb--Ramond and bumblebee gravity with spontaneous Lorentz violation and in ModMax nonlinear electrodynamics, share the metric function $f=A-2M/r+B/r^2$ with $g_{tt}g_{rr}=-C$. We ask which of their properties depend only on a universal combination of parameters and which distinguish the theories. A rescaling of time shows that every member is fixed by $m=M/A$, $\nu=AB/M^2$ and $\Ceff=C/A$. We prove that the thermodynamic topological number is $W=0$ for every charged member, with winding numbers equal to the sign of the heat capacity and that the light ring carries topological charge $-1$ at $r=m(3+\sqrt{9-8\nu})/2$ independently of $\Ceff$. For scalar and axial electromagnetic test fields we derive an exact spectral map onto the Reissner--Nordstr\"om spectrum at the non-integer multipole $\Ceff\ell(\ell+1)$. Analytically, at equal $\nu$ the photon sphere, critical impact parameter and light-ring frequency coincide, whereas the Lyapunov exponent and Hawking temperature shift by $+11.8\%$ ($\Ceff=0.8$) and $-8.7\%$ ($\Ceff=1.2$). Sixth-order WKB--Pad\'e, time-domain and scattering calculations confirm the resulting shifts of the spectra. For probes that couple only to the metric, ModMax black holes are indistinguishable from Reissner--Nordstr\"om ones and Kalb--Ramond and bumblebee black holes with opposite Lorentz-violating parameters and related masses and charges are degenerate. The quasinormal-mode/grey-body correspondence holds across the class with maximal errors below $1.3\times10^{-2}$ ($\ell=1$) and $2.1\times10^{-3}$ ($\ell=2$), without deterioration in the range studied, up to $\nu=0.999$.
\end{abstract}
\maketitle

\section{Introduction}\label{sec:intro}
Black holes are the cleanest laboratories in which a gravitational theory can be confronted with observation. The ringdown of the remnant formed in a binary merger is dominated by its quasinormal modes (QNMs) \cite{LIGO2016} and the image of a supermassive black hole is bounded by the critical curve of its photon sphere \cite{EHT2019}. Both observables are controlled by the same region of spacetime, the vicinity of the unstable circular null orbit and both are therefore natural probes of deviations from general relativity \cite{KokkotasSchmidt1999,Berti2009,KonoplyaZhidenko2011}. The Reissner--Nordstr\"om (RN) solution \cite{Reissner1916,Nordstrom1918} is the standard reference for charged black holes and a large number of modified theories produce charged solutions that look superficially similar to it.

Spontaneous breaking of Lorentz symmetry is one of the best-motivated sources of such modifications. It arises when a tensor field acquires a nonzero vacuum expectation value, as first discussed in string field theory by Kosteleck\'y and Samuel \cite{KosteleckySamuel1989} and later organized within the gravitational Standard-Model Extension \cite{Kostelecky2004}. The two simplest realizations couple gravity non-minimally to a vector (bumblebee) field or to an antisymmetric rank-two (Kalb--Ramond, KR) field \cite{KalbRamond1974,Altschul2010}. Static black holes in KR gravity were obtained in Refs.~\cite{Lessa2020,Yang2023KR} and the electrically charged solution was derived by Duan, Zhao and Yang \cite{Duan2024}. In bumblebee gravity the Schwarzschild-like solution of Casana \emph{et al.} \cite{Casana2018} has $g_{tt}g_{rr}\neq-1$ and the charged solution with a non-minimally coupled Maxwell field was recently constructed by Liu, Guo, Wei and Liu \cite{Liu2025BB}. A different route to RN-like geometries is nonlinear electrodynamics. The ModMax theory \cite{Bandos2020} is the unique extension of Maxwell electrodynamics that preserves both conformal and duality invariance and its static black hole is RN with a screened charge \cite{FloresAlfonso2021}.

Each of these solutions has been studied separately and with considerable overlap. For charged KR black holes the thermodynamic topology \cite{Alipour2025}, grey-body factors and photon-sphere charges \cite{Hosseinifar2024} and coupled gravito-electromagnetic QNMs \cite{GuGuoLiu2026} have been computed and QNMs and grey-body factors of the neutral KR black hole were obtained in Ref.~\cite{GuoTanLiu2024}. For the charged bumblebee black hole the coupled QNM spectrum was computed in Ref.~\cite{Li2026BB} and for ModMax black holes QNMs and grey-body bounds were reported in Ref.~\cite{Pantig2022}. Because the metric functions of all these solutions have the same algebraic form, it is natural to suspect that many of the reported dependences on the Lorentz-violating or nonlinear parameters are not independent results but different coordinate expressions of one and the same geometry. To our knowledge, this question has not been addressed.

Two developments make the question timely. The first is the topological approach to black-hole thermodynamics and to light rings. Wei, Liu and Mann showed that black-hole solutions can be treated as defects of a vector field built from a generalized free energy, with a total topological number $W$ that classifies the solution \cite{WeiLiuMann2022}. Cunha and Herdeiro proved, with a related construction, that stationary black holes possess at least one standard light ring, with topological charge $-1$ \cite{Cunha2017,CunhaHerdeiro2020,Wei2020}. Topological numbers are by construction insensitive to continuous deformations, so it is important to know precisely which deformations they cannot detect. The second development is the correspondence between QNMs and grey-body factors established by Konoplya and Zhidenko \cite{KonoplyaZhidenko2024,KonoplyaZhidenko2025}. It expresses the transmission coefficient through the fundamental mode and the first overtone and it becomes exact in the eikonal limit, where QNMs are determined by the angular velocity and Lyapunov exponent of the light ring \cite{Cardoso2009,KonoplyaStuchlik2017}. Its accuracy has mostly been examined case by case.

In this paper we treat the four black holes as members of one class,
\begin{equation}
\dd s^2=-f(r)\,\dd t^2+\frac{C}{f(r)}\,\dd r^2+r^2\dd\Omega^2,\qquad f(r)=A-\frac{2M}{r}+\frac{B}{r^2},
\label{eq:class}
\end{equation}
with constants $A$, $B$, $C$ fixed by each theory and ask four questions. (a) Is the thermodynamic topological number the same for the whole class? (b) Are the photon-sphere charge and location universal? (c) Do QNMs and grey-body factors carry theory-specific information that topology cannot see? (d) Does the QNM--grey-body correspondence hold equally well across the class, including near extremality?

The new results are the following. We show that a rescaling of time reduces every member to a canonical form specified by three numbers, $m=M/A$, $\nu=AB/M^2$ and $\Ceff=C/A$ and that $\Ceff$ cannot be removed by any coordinate change because it encodes a solid-angle defect. We prove that $W=0$ for all charged members, that each winding number equals the sign of the heat capacity and that the light-ring charge and location in units of $m$ depend on $\nu$ alone. For test fields we derive an exact spectral map onto RN at a non-integer multipole, which makes the role of $\Ceff$ explicit and explains the pattern of accuracy of the QNM--grey-body correspondence. We confirm these statements with sixth-order WKB--Pad\'e frequencies, characteristic time-domain integration and direct integration of the scattering problem and we identify two exact degeneracies within the class for probes that couple only to the metric, together with the electromagnetic probes that can break them.

The paper is organized as follows. Section~\ref{sec:class} introduces the class, the mapping of theories and the canonical form. Section~\ref{sec:thermo} treats thermodynamics and thermodynamic topology and Sect.~\ref{sec:lightring} the photon sphere and light-ring topology. Quasinormal modes are studied in Sect.~\ref{sec:qnm} and grey-body factors with the correspondence in Sect.~\ref{sec:gbf}. Section~\ref{sec:compare} compares the theories and Sect.~\ref{sec:concl} summarizes the answers to (a)--(d). We use $G=c=\hbar=k_B=1$ and, in numerical work, $M=1$.

\section{The class of black holes and the mapping of theories}\label{sec:class}
This section fixes the mapping of each theory onto the constants $(A,B,C)$, introduces the canonical form of the class and discusses its asymptotic structure and the choice of time normalization.

\subsection{Theory map}
All four solutions belong to the class (\ref{eq:class}) exactly and the mapping is collected in Table~\ref{tab:map}.

\begin{itemize}
\item For RN, $A=1$, $B=Q^2$ and $C=1$.
\item In Kalb--Ramond gravity \cite{Duan2024}, $f=\frac{1}{1-\ell}-\frac{2M}{r}+\frac{Q^2}{(1-\ell)^2r^2}$ and $g_{rr}=1/f$, with $\ell=\xi_2b^2/2$ built from the non-minimal coupling $\xi_2$ and the vacuum value $b^2$ of the KR field. The conserved charge is $Q$, the electrostatic potential is $\Phi=Q/[(1-\ell)r]$ and $Q_{\rm eff}=Q/(1-\ell)$.
\item In bumblebee gravity \cite{Liu2025BB}, $f=1-\frac{2M}{r}+\frac{2(1+\ell)Q_0^2}{(2+\ell)r^2}$ and $g_{rr}=(1+\ell)/f$, with $\ell=\xi b^2$. Here $Q_0$ is the coefficient of the potential $\phi=Q_0/r$ and the conserved charge is $Q=2(1+\ell)Q_0/(2+\ell)$, so that $B=Q_0Q=(2+\ell)Q^2/[2(1+\ell)]$ and $C=1+\ell$.
\item In ModMax electrodynamics \cite{FloresAlfonso2021}, $f=1-\frac{2M}{r}+\frac{e^{-\gamma}Q^2}{r^2}$ and $g_{rr}=1/f$, with ModMax parameter $\gamma\ge0$.
\end{itemize}

\begin{table}[H]
\centering
\caption{Mapping of the four theories onto the class (\ref{eq:class}) and the canonical parameters of Eq.~(\ref{eq:canonical}).}
\label{tab:map}
\begin{ruledtabular}
\begin{tabular}{lccccc}
Theory & $A$ & $B$ & $C$ & $\nu=AB/M^2$ & $\Ceff=C/A$\\
\hline
RN & $1$ & $Q^2$ & $1$ & $Q^2/M^2$ & $1$\\[2pt]
Kalb--Ramond & $\frac{1}{1-\ell}$ & $\frac{Q^2}{(1-\ell)^2}$ & $1$ & $\frac{Q^2}{(1-\ell)^3M^2}$ & $1-\ell$\\[4pt]
Bumblebee & $1$ & $\frac{(2+\ell)Q^2}{2(1+\ell)}$ & $1+\ell$ & $\frac{(2+\ell)Q^2}{2(1+\ell)M^2}$ & $1+\ell$\\[4pt]
ModMax & $1$ & $e^{-\gamma}Q^2$ & $1$ & $e^{-\gamma}Q^2/M^2$ & $1$\\
\end{tabular}
\end{ruledtabular}
\end{table}

\subsection{Canonical form}
Writing $f=AF$ with
\begin{equation}
F(r)=1-\frac{2m}{r}+\frac{q^2}{r^2},\qquad m=\frac MA,\qquad q^2=\frac BA,
\end{equation}
and introducing $\tau=\sqrt{A}\,t$, the line element becomes
\begin{equation}
\dd s^2=-F\,\dd\tau^2+\Ceff\frac{\dd r^2}{F}+r^2\dd\Omega^2,\qquad \Ceff=\frac CA .
\label{eq:canonical}
\end{equation}
The angular part is unchanged, so $r$ remains the areal radius and cannot be rescaled. The geometry of every member is therefore fixed by the length scale $m$, the dimensionless charge
\begin{equation}
\nu\equiv\frac{q^2}{m^2}=\frac{AB}{M^2},
\label{eq:nu}
\end{equation}
and the constant $\Ceff$. Table~\ref{tab:map} shows that $\Ceff=1$ for RN and ModMax, $\Ceff=1-\ell$ for KR and $\Ceff=1+\ell$ for bumblebee gravity. For KR the combination $B/A^2$ equals $Q^2$, but the combination that controls the geometry is $AB/M^2$, together with $m=(1-\ell)M$.

Two consequences follow immediately. First, the ModMax black hole is the RN black hole with $Q\to e^{-\gamma/2}Q$, so that for any probe that couples only to the metric the two are identical. Second, a KR black hole with parameters $(M,Q,\ell)$ and a bumblebee black hole with $(M',Q',\ell')$ have the same canonical metric and are therefore indistinguishable for probes that couple only to the metric, whenever
\begin{equation}
\ell'=-\ell,\qquad M'=(1-\ell)M,\qquad \frac{(2+\ell')Q'^2}{2(1+\ell')}=\frac{Q^2}{1-\ell}.
\label{eq:degeneracy}
\end{equation}

\subsection{Asymptotic structure and time normalization}
For $r\to\infty$, Eq.~(\ref{eq:canonical}) tends to $-\dd\tau^2+\Ceff\dd r^2+r^2\dd\Omega^2$. In terms of the proper radial distance $\rho=\sqrt{\Ceff}\,r$,
\begin{equation}
\dd s^2\to-\dd\tau^2+\dd\rho^2+\frac{\rho^2}{\Ceff}\,\dd\Omega^2,
\end{equation}
so that for $\Ceff\neq1$ the spacetime is asymptotically flat only up to a solid-angle defect, as for a global monopole \cite{BarriolaVilenkin1989}. The defect is a deficit for $\Ceff>1$ (bumblebee with $\ell>0$) and an excess for $\Ceff<1$ (KR with $\ell>0$). It is a coordinate-invariant property, since the area of a large sphere of proper radius $\rho$ is $4\pi\rho^2/\Ceff$.

The Killing vector $\partial_t$ has norm $-A$ at infinity. We refer to frequencies and temperatures measured with respect to $t$ as Convention~I, which is the convention of the original papers \cite{Duan2024,Liu2025BB} and to those measured with respect to $\tau$, the proper time of static observers at infinity, as Convention~II. They are related by $\omega_{\rm I}=\sqrt A\,\omega_{\rm II}$ and $T_{\rm I}=\sqrt A\,T_{\rm II}$ and they differ only for KR. Tables and parameter scans below use Convention~I with $M=1$, whereas comparisons of the physics at equal $\nu$ use Convention~II in units of $m$.

\section{Thermodynamics and thermodynamic topology}\label{sec:thermo}
We first derive the thermodynamic quantities of the whole class, including the normalization ambiguity of the first law for $C\neq1$ and then prove that the thermodynamic topological number is universal.

\subsection{Horizons, temperature and the first law}
The horizons are the roots of $Ar^2-2Mr+B=0$,
\begin{equation}
r_\pm=\frac{M\pm\sqrt{M^2-AB}}{A}=m\left(1\pm\sqrt{1-\nu}\right),
\label{eq:horizons}
\end{equation}
so that a black hole exists for $\nu\le1$, with the extremal configuration $\nu=1$, $r_+=r_-=m$. In terms of the theory parameters, $Q^2\le(1-\ell)^3M^2$ for KR, $Q^2\le2(1+\ell)M^2/(2+\ell)$ for bumblebee and $Q^2\le e^{\gamma}M^2$ for ModMax (Fig.~\ref{fig:phase}). The class requires $A>0$ and $C>0$, i.e.\ $\ell<1$ for KR and $\ell>-1$ for bumblebee gravity. Within this domain, a black hole with a non-degenerate outer horizon requires $\nu<1$. We do not examine further restrictions that the field equations of the underlying theories may impose on $\ell$.

The surface gravity of $\partial_t$ follows from $\kappa=\lim_{r\to r_+}\sqrt{g^{rr}}\,\partial_r\sqrt{-g_{tt}}=f'(r_+)/(2\sqrt C)$. With $M=(Ar_+^2+B)/(2r_+)$ this gives
\begin{equation}
T_{\rm I}=\frac{Ar_+^2-B}{4\pi\sqrt{C}\,r_+^3},\qquad T_{\rm II}=\frac{r_+^2-q^2}{4\pi\sqrt{\Ceff}\,r_+^3}.
\label{eq:T}
\end{equation}
$T_{\rm I}$ reproduces the KR temperature of Ref.~\cite{Duan2024} and contains the factor $1/\sqrt{1+\ell}$ found for bumblebee black holes \cite{Liu2025BB}.

The mass function $M(r_+,B)=\frac12(Ar_++B/r_+)$ satisfies $(\partial M/\partial r_+)_B=\sqrt C\,T_{\rm I}\,\dd(\pi r_+^2)/\dd r_+$. Hence the first law in the form $\dd M=T\dd S$ with the area law $S=\pi r_+^2$ \cite{Bekenstein1973,Hawking1975} holds only for $C=1$. For $C\neq1$ the energy or the entropy must be renormalized. The general consistent assignment is
\begin{equation}
E=\frac{\kappa_S\,M}{\sqrt C\,A^{p/2}},\qquad S=\kappa_S\,\pi r_+^2,\qquad
\left(\frac{\partial E}{\partial r_+}\right)_B=T\left(\frac{\partial S}{\partial r_+}\right)_B,
\label{eq:firstlaw}
\end{equation}
for any constant $\kappa_S>0$, with $p=0$ (Convention~I) or $p=1$ (Convention~II). The choices found in the literature are special cases. The value $\kappa_S=1$ keeps the area law, $\kappa_S=\sqrt{1+\ell}$ reproduces the entropy $S=\sqrt{1+\ell}\,\pi r_+^2$ used for charged bumblebee black holes \cite{Liu2025BB} and $\kappa_S=1+\ell$ reproduces the Iyer--Wald covariant phase-space assignment for the neutral bumblebee black hole \cite{An2024}. The ambiguity reflects the non-minimal coupling, for which the Wald entropy differs from the area \cite{Wald1993,Mai2023} and the solid-angle defect, which prevents a unique asymptotic normalization of the energy.

At fixed $r_+$ one has $(\partial M/\partial B)_{r_+}=1/(2r_+)$. For RN this reproduces $\partial M/\partial Q=Q/r_+$. For KR it gives $\partial M/\partial Q=\Phi_+\,\partial Q_{\rm eff}/\partial Q$, in agreement with Ref.~\cite{Duan2024}. For ModMax it gives $\partial M/\partial Q=e^{-\gamma}Q/r_+$, the horizon value of $A_t$ and for bumblebee gravity $\partial M/\partial Q=Q_0/r_+=\phi(r_+)$. Because $M$ is homogeneous of degree $\frac12$ in $(S,B)$ at fixed $A$ and $C$, Euler's theorem gives the Smarr relation
\begin{equation}
E=2TS+2\Phi_BB,\qquad \Phi_B=\frac{\kappa_S}{2\sqrt CA^{p/2}r_+},
\end{equation}
in which the dimensionless parameters $\ell$ and $\gamma$ do not appear.

\subsection{Heat capacity, Davies point and free energy}
\begin{figure}[H]
\centering
\subfloat[]{{\includegraphics[height=2 in, width=3 in]{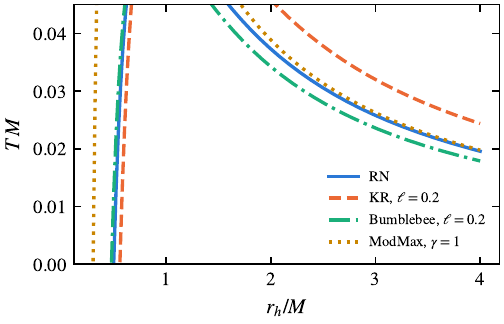}}}
\qquad
\subfloat[]{{\includegraphics[height=2 in, width=3 in]{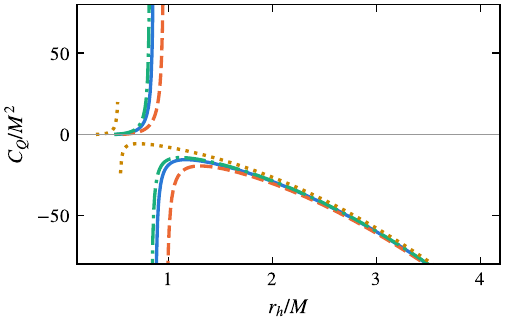}}}
\qquad
\subfloat[]{{\includegraphics[height=2 in, width=3 in]{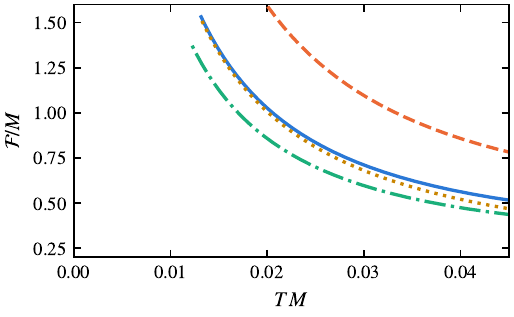}}}
\caption{Thermodynamics for $Q=0.5M$ (Convention~I, $\kappa_S=1$). (a) Hawking temperature, with markers at the Davies point $r_D=\sqrt{3B/A}$. (b) Heat capacity $C_Q$, Eq.~(\ref{eq:CQ}). (c) Free energy $\mathcal F$ as a function of temperature.}
\label{fig:thermo}
\end{figure}

From Eq.~(\ref{eq:T}), $\partial_{r_+}T\propto(3B-Ar_+^2)/r_+^4$ and
\begin{equation}
C_Q=T\left(\frac{\partial S}{\partial T}\right)_B=2\pi\kappa_S\,r_+^2\,\frac{Ar_+^2-B}{3B-Ar_+^2}.
\label{eq:CQ}
\end{equation}
The heat capacity is independent of $C$ and of the time convention and $\kappa_S$ enters only as a positive factor. The Davies point \cite{Davies1977} lies at $r_D=\sqrt{3B/A}=\sqrt3\,q$. By Eq.~(\ref{eq:horizons}) it coincides with the outer horizon when $1+\sqrt{1-\nu}=\sqrt{3\nu}$, that is, at
\begin{equation}
\nu_D=\frac{AB}{M^2}=\frac34
\end{equation}
for every member. Small black holes with $\nu>3/4$ are locally stable ($C_Q>0$) and larger ones are unstable. The free energy is
\begin{equation}
\mathcal F=E-TS=\kappa_S\,\frac{Ar_+^2+3B}{4\sqrt C A^{p/2}r_+}.
\end{equation}
The topological number of Sect.~\ref{sec:topo} is invariant under the positive constant rescalings $\kappa_S$ and $A^{-p/2}$ considered here, which leave the zeros and the sign of the vector field unchanged. It is not claimed to be invariant under other redefinitions of the ensemble.
Figure~\ref{fig:thermo} shows $T$, $C_Q$ and $\mathcal F(T)$ for $Q=0.5M$. In Convention~I the KR curves are displaced from RN because both $A$ and $m=(1-\ell)M$ change, whereas the position of the Davies point relative to $r_+$ and the sign structure of $C_Q$ are common to all members.

\subsection{Thermodynamic topology}\label{sec:topo}
Following Wei, Liu and Mann \cite{WeiLiuMann2022}, we introduce the generalized free energy $\mathcal F_\tau=E-S/\tau$, where $\tau$ is the inverse temperature of the ensemble and the vector field
\begin{equation}
\phi=\left(\phi^r,\phi^\Theta\right)=\left(\frac{\partial\mathcal F_\tau}{\partial r_+},\,-\cot\Theta\csc\Theta\right),\qquad
\phi^r=2\pi\kappa_S\,r_+\left[T(r_+)-\frac1\tau\right].
\label{eq:phitopo}
\end{equation}
Its zeros lie at $\Theta=\pi/2$ and $\tau=1/T(r_+)$,
\begin{equation}
\tau(r_+)=\frac{4\pi\sqrt CA^{p/2}\,r_+^3}{Ar_+^2-B},\qquad r_+>\sqrt{B/A}.
\end{equation}
For $B>0$ the function $\tau(r_+)$ diverges at both ends and has a single minimum at $r_D$,
\begin{equation}
\tau_c=\tau(r_D)=\frac{6\sqrt3\,\pi\sqrt CA^{p/2}\sqrt B}{A^{3/2}},
\label{eq:tauc}
\end{equation}
which reduces to $6\sqrt3\pi Q$ for RN. For $\tau>\tau_c$ there are two zeros $r_1<r_D<r_2$ and none for $\tau<\tau_c$.

\begin{figure}[H]
\centering
\subfloat[]{{\includegraphics[height=2 in, width=3 in]{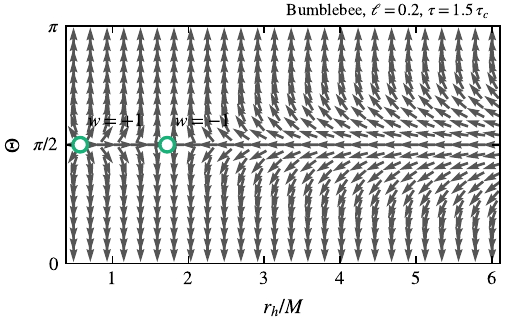}}}
\qquad
\subfloat[]{{\includegraphics[height=2 in, width=3 in]{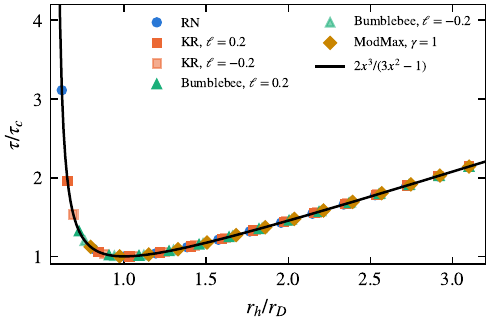}}}
\caption{(a) Normalized vector field $\phi/|\phi|$ of Eq.~(\ref{eq:phitopo}) for the bumblebee black hole with $Q=0.5M$, $\ell=0.2$ at $\tau=1.5\tau_c$. Circles mark the zeros with winding numbers $+1$ and $-1$. (b) Zero curves $\tau(r_+)/\tau_c$ against $r_+/r_D$ for six members (markers) and the universal curve (\ref{eq:collapse}) (line).}
\label{fig:topology}
\end{figure}

\begin{figure}[H]
\centering
\subfloat[]{{\includegraphics[height=2 in, width=3 in]{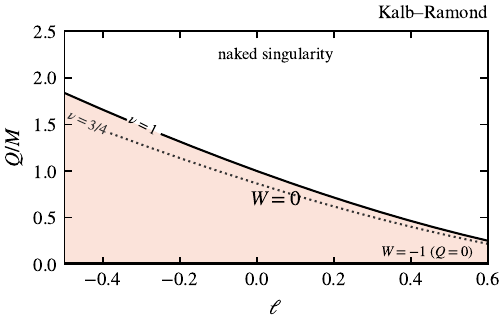}}}
\qquad
\subfloat[]{{\includegraphics[height=2 in, width=3 in]{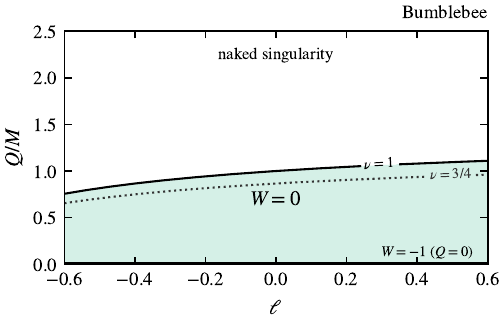}}}
\qquad
\subfloat[]{{\includegraphics[height=2 in, width=3 in]{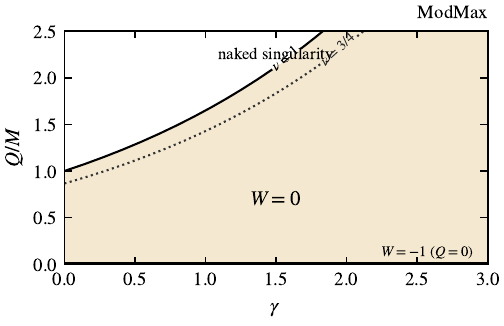}}}
\caption{Black-hole regions (shaded) in the parameter planes of (a) KR, (b) bumblebee and (c) ModMax theories. Solid lines are the extremal surfaces $\nu=1$ and dotted lines the Davies surfaces $\nu=3/4$. The topological number is $W=0$ throughout the shaded regions and $W=-1$ on the line $Q=0$.}
\label{fig:phase}
\end{figure}

At a zero the Jacobian of $\phi$ is diagonal, because $\phi^r$ is independent of $\Theta$ and $\phi^\Theta$ is independent of $r_+$. Its entries are $\partial_\Theta\phi^\Theta|_{\pi/2}=\csc^3\Theta+\cot^2\Theta\csc\Theta|_{\pi/2}=1$ and $\partial_r\phi^r=2\pi\kappa_S\,r_iT'(r_i)$. The winding number is therefore
\begin{equation}
w_i=\operatorname{sign}T'(r_i)=\operatorname{sign}C_Q(r_i),
\end{equation}
so that the small black hole carries $w_1=+1$ and the large one $w_2=-1$ and
\begin{equation}
W=w_1+w_2=0\quad(B>0),\qquad W=-1\quad(B=0).
\label{eq:W}
\end{equation}
The constants $\kappa_S$, $\sqrt C$ and $A^{p/2}$ only multiply $\tau(r_+)$ by a positive number, which moves the zeros without creating or annihilating them, while the shape of $\tau(r_+)$ is fixed by $Ar_+^2-B$. Hence $W$ is independent of $A$, $C$, the time convention, the entropy normalization and the theory. Moreover, in the variables $x=r_+/r_D$ all zero curves collapse onto
\begin{equation}
\frac{\tau}{\tau_c}=\frac{2x^3}{3x^2-1}.
\label{eq:collapse}
\end{equation}
Figure~\ref{fig:topology}(a) shows the normalized field for a bumblebee black hole with its two zeros and Fig.~\ref{fig:topology}(b) shows the collapse (\ref{eq:collapse}) for all members. The phase diagrams of Fig.~\ref{fig:phase} summarize the result. Throughout the black-hole region of each theory $W=0$ and only the uncharged line carries $W=-1$. The answer to question (a) is therefore affirmative and it extends the results reported for individual members \cite{Alipour2025,Hosseinifar2024} to the whole class.

\section{Photon sphere and light-ring topology}\label{sec:lightring}
This section shows that the location and topological charge of the light ring are fixed by $\nu$, whereas its Lyapunov exponent depends on $\Ceff$.

\subsection{Location and topological charge}
For null geodesics in the equatorial plane, with $E=f\dot t$ and $L=r^2\dot\varphi$, the radial equation reads $\dot r^2=C^{-1}(E^2-fL^2/r^2)$. Circular orbits are extrema of $H(r)=\sqrt f/r$, which does not involve $C$ and the condition $(f/r^2)'=0$ gives $Ar^2-3Mr+2B=0$, whose outer root is
\begin{equation}
\rph=\frac{3M+\sqrt{9M^2-8AB}}{2A}=m\,x_c,\qquad x_c=\frac{3+\sqrt{9-8\nu}}{2}.
\label{eq:rph}
\end{equation}
The second root lies between the horizons, where $f<0$. Following Refs.~\cite{CunhaHerdeiro2020,Wei2020}, we define $H(r,\theta)=\sqrt{-g_{tt}/g_{\varphi\varphi}}=\sqrt f/(r\sin\theta)$ and the field
\begin{equation}
\phi_{\rm LR}=\left(\frac{\partial_rH}{\sqrt{g_{rr}}},\frac{\partial_\theta H}{\sqrt{g_{\theta\theta}}}\right)=\left(\sqrt{\frac fC}\,\partial_rH,\;-\frac{\sqrt f\cos\theta}{r^2\sin^2\theta}\right).
\end{equation}
Outside the horizon its only zero is $(\rph,\pi/2)$. There the Jacobian is diagonal, since both off-diagonal derivatives are proportional to $\cos\theta$. Its radial entry, $\partial_r\phi^r=\sqrt{f/C}\,H''(\rph)$, is negative because $H$ has a maximum at $\rph$ and its angular entry, $\partial_\theta\phi^\theta=\sqrt f/r^2$, is positive. The topological charge is therefore $Q_{\rm LR}=-1$ for every member and $C$ enters only through the positive factor $1/\sqrt C$. In units of $m$ the location depends only on $\nu$, which answers question (b) affirmatively.

\subsection{Impact parameter, angular velocity and Lyapunov exponent}
Using the identities $f(\rph)=(M\rph-B)/\rph^2$ and $x_c^2-2x_c+\nu=x_c-\nu$, the critical impact parameter and the angular velocity of the light ring are, in Convention~II,
\begin{equation}
b_c=m\,\frac{x_c^2}{\sqrt{x_c-\nu}},\qquad m\,\Omega_c=\frac{\sqrt{x_c-\nu}}{x_c^2}=\frac{m}{b_c},
\label{eq:Omega}
\end{equation}
both independent of $\Ceff$. The Lyapunov exponent follows from the curvature of the radial potential, $\lambda^2=f_c(2f_c-\rph^2f''_c)/(2C\rph^2)$ \cite{Cardoso2009}, which gives
\begin{equation}
\lambda_{\rm I}=\sqrt{\frac{(M\rph-B)(3M\rph-4B)}{C\,\rph^6}},\qquad
m\,\lambda_{\rm II}=\frac{1}{\sqrt{\Ceff}}\,\frac{\sqrt{(x_c-\nu)(3x_c-4\nu)}}{x_c^3}.
\label{eq:lambda}
\end{equation}
For $\nu=0$, $\Ceff=1$ one recovers $M\Omega_c=M\lambda=1/(3\sqrt3)$. The ratio
\begin{equation}
\frac{\Omega_c}{\lambda}=\sqrt{\Ceff}\,\frac{x_c}{\sqrt{3x_c-4\nu}}
\label{eq:ratio}
\end{equation}
is independent of the mass normalization and of the time convention and it is the simplest quantity that carries $\Ceff$. Comparing with Eq.~(\ref{eq:T}) one also finds that $T_{\rm II}$ and $\lambda_{\rm II}$ scale identically with $\Ceff$, so that $T/\lambda$ depends on $\nu$ alone.

\begin{figure}[H]
\centering
\subfloat[]{{\includegraphics[height=1.5 in, width=2 in]{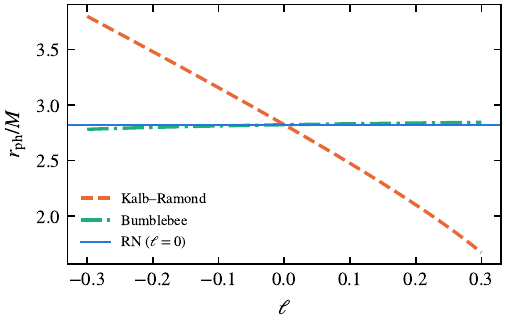}}}
\qquad
\subfloat[]{{\includegraphics[height=1.5 in, width=2 in]{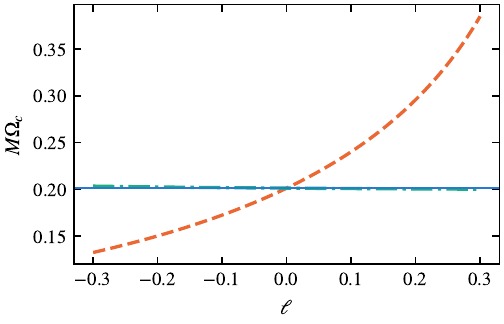}}}
\qquad
\subfloat[]{{\includegraphics[height=1.5 in, width=2 in]{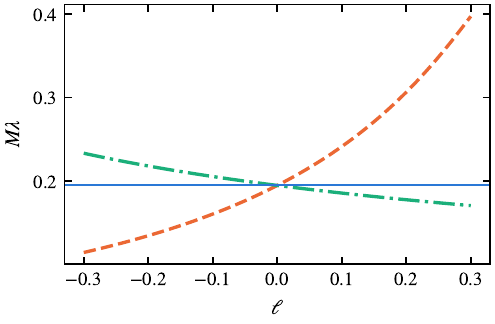}}}
\qquad
\subfloat[]{{\includegraphics[height=1.5 in, width=2 in]{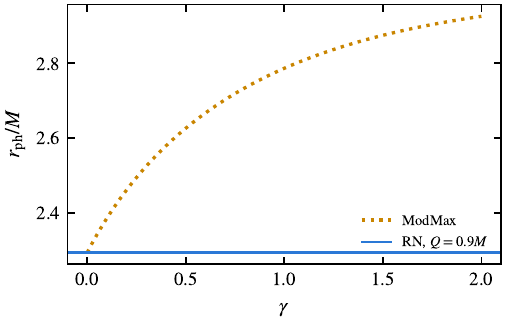}}}
\qquad
\subfloat[]{{\includegraphics[height=1.5 in, width=2 in]{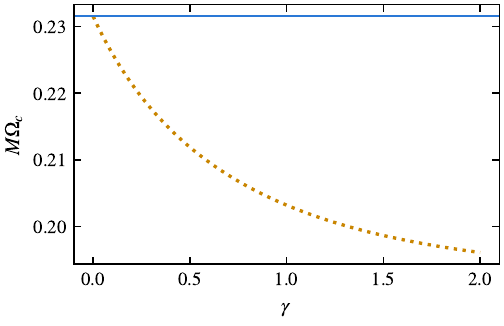}}}
\qquad
\subfloat[]{{\includegraphics[height=1.5 in, width=2 in]{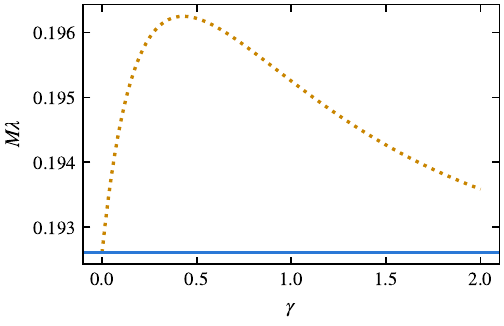}}}
\caption{Photon-sphere radius, light-ring angular velocity and Lyapunov exponent (Convention~I). The top row shows KR and bumblebee black holes with $Q=0.5M$ against $\ell$ and the bottom row ModMax black holes with $Q=0.9M$ against $\gamma$. Horizontal lines give the RN values.}
\label{fig:lightring}
\end{figure}

Figure~\ref{fig:lightring} shows $\rph$, $\Omega_c$ and $\lambda$ in Convention~I for $Q=0.5M$ as functions of $\ell$ and for $Q=0.9M$ as functions of $\gamma$. For bumblebee gravity $\rph$ and $\Omega_c$ change only through $\nu$, which varies weakly with $\ell$, while $\lambda$ decreases as $\ell$ grows because $\Ceff=1+\ell$. For KR all three quantities change strongly, mainly because $m=(1-\ell)M$ and $A=1/(1-\ell)$ change the units of length and time. For ModMax only $\nu$ changes.

\section{Quasinormal modes}\label{sec:qnm}
We now derive the master equations for test fields, prove the spectral map onto RN and present the numerical spectra.

\subsection{Master equations and spectral map}
\begin{figure}[H]
\centering
\subfloat[]{{\includegraphics[height=2 in, width=3 in]{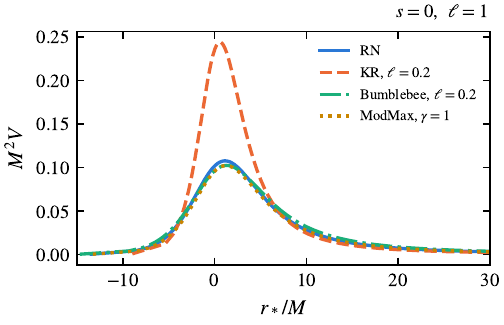}}}
\qquad
\subfloat[]{{\includegraphics[height=2 in, width=3 in]{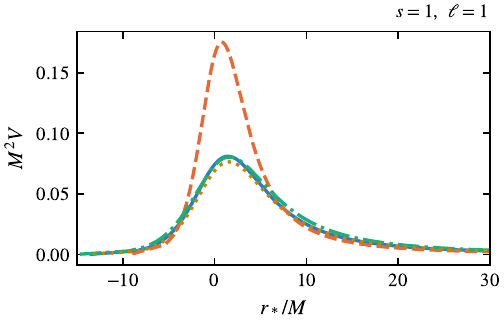}}}
\caption{Effective potentials (Convention~I, $Q=0.5M$) as functions of the tortoise coordinate for (a) $s=0$, $\ell=1$ and (b) $s=1$, $\ell=1$.}
\label{fig:pot}
\end{figure}

For a massless scalar field ($s=0$) with $\Phi=e^{-i\omega t}Y_{\ell m}\psi(r)/r$ and for the axial mode of a test Maxwell field ($s=1$), the field equations reduce to
\begin{equation}
\frac{\dd^2\psi}{\dd r_*^2}+\left(\omega^2-V_s\right)\psi=0,\qquad \frac{\dd r_*}{\dd r}=\frac{\sqrt C}{f},
\end{equation}
\begin{equation}
V_0=f\left[\frac{\ell(\ell+1)}{r^2}+\frac{f'}{C\,r}\right],\qquad V_1=f\,\frac{\ell(\ell+1)}{r^2},
\label{eq:V}
\end{equation}
They follow from the Klein--Gordon equation with $\sqrt{-g}=\sqrt C\,r^2\sin\theta$ and from the $\varphi$-component of $\partial_\nu(\sqrt{-g}F^{\varphi\nu})=0$ for the axial mode $A_\varphi=a(r)\,e^{-i\omega t}\sin\theta\,\partial_\theta Y_{\ell m}$, once the radial derivative is expressed through $\dd/\dd r_*=(f/\sqrt C)\,\dd/\dd r$. Both potentials are special cases of $V_s=f\ell(\ell+1)/r^2+(1-s^2)(fg)'/(2r)$ with $g=f/C$. For a Maxwell field minimally coupled to the metric the polar sector gives the same potential by electromagnetic duality, a property that is examined below for the KR and ModMax members. The effective potentials are shown in Fig.~\ref{fig:pot}. These are test fields. Gravitational perturbations of the charged solutions are coupled to perturbations of the electromagnetic, KR or bumblebee fields and depend on the field equations of each theory \cite{GuGuoLiu2026,Li2026BB}, so they lie outside the class.

The $s=1$ field is a Maxwell field that couples only to the metric. In bumblebee gravity this is also the linearized equation of the theory's own photon, since the coupling of the bumblebee field to $F_{\mu\nu}F^{\mu\nu}$ reduces to a constant rescaling on the vacuum $B^\mu B_\mu=b^2$ \cite{Liu2025BB}. In KR gravity the interaction $\eta B^{\alpha\beta}B^{\gamma\rho}F_{\alpha\beta}F_{\gamma\rho}$ modifies Maxwell's equations to $\nabla^\nu(F_{\mu\nu}+2\eta B_{\mu\nu}B^{\alpha\beta}F_{\alpha\beta})=0$ \cite{Duan2024}. Because the background KR field has a $B_{tr}$ component, the extra term vanishes for axial perturbations but not for polar ones. In ModMax electrodynamics the photon is birefringent, so that one polarization propagates on the background light cone and the other on an effective metric with its own photon sphere \cite{GuzmanHerrera2024}. Our $s=1$ results therefore apply to the axial sector in all members and to both sectors only for RN and bumblebee black holes.

\begin{figure}[H]
\centering
\subfloat[]{{\includegraphics[height=2 in, width=3 in]{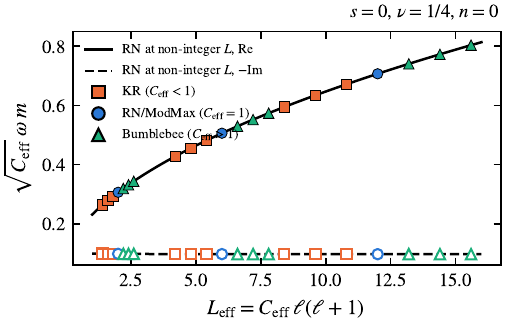}}}
\qquad
\subfloat[]{{\includegraphics[height=2 in, width=3 in]{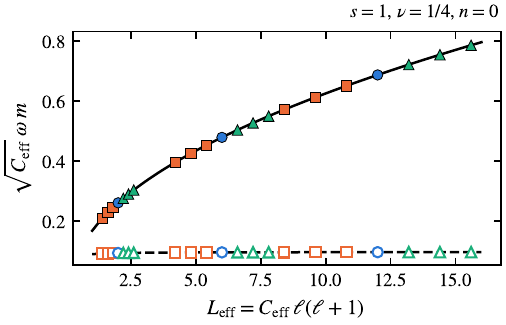}}}
\caption{The spectral map (\ref{eq:specmap}) for $\nu=1/4$, $n=0$ and (a) $s=0$, (b) $s=1$. Lines show RN frequencies at continuous $L$ and markers show $\sqrt{\Ceff}\,\omega m$ for members with $\Ceff\in\{0.7,\dots,1.3\}$ and $\ell=1,2,3$, plotted at $L_{\rm eff}=\Ceff\ell(\ell+1)$, with filled markers for the real part and open markers for minus the imaginary part.}
\label{fig:specmap}
\end{figure}

In canonical variables, with $x$ the RN tortoise coordinate ($\dd x=\dd r/F$, so that $r_*=\sqrt{\Ceff}\,x$), the master equation becomes
\begin{equation}
\frac{\dd^2\psi}{\dd x^2}+\Ceff\left(\omega_{\rm II}^2-V_s\right)\psi=0,\qquad
\Ceff V_s=F\,\frac{\Ceff\,\ell(\ell+1)}{r^2}+(1-s)\,\frac{FF'}{r}.
\end{equation}
The right-hand side is exactly the RN potential of spin $s$, mass $m$ and charge $q$ with $\ell(\ell+1)$ replaced by $L_{\rm eff}=\Ceff\,\ell(\ell+1)$. Hence, for both $s=0$ and $s=1$,
\begin{equation}
\omega_{\rm II}(m,\nu,\Ceff;\ell,n,s)=\frac{1}{\sqrt{\Ceff}}\;\omega^{\rm RN}\!\left(m,\nu;L_{\rm eff}=\Ceff\,\ell(\ell+1),n,s\right),
\label{eq:specmap}
\end{equation}
with $\omega_{\rm I}=\sqrt A\,\omega_{\rm II}$. This relation is exact and involves no eikonal approximation. The boundary conditions, purely ingoing at the horizon and purely outgoing at infinity, are invariant under the constant rescaling $r_*=\sqrt{\Ceff}\,x$, so the map holds for the whole spectrum. It states that the QNM spectrum of any member is an RN spectrum evaluated at a non-integer multipole and rescaled in time. Figure~\ref{fig:specmap} shows the map at work. Frequencies of members with $\Ceff$ between $0.7$ and $1.3$, multiplied by $\sqrt{\Ceff}$ and plotted against $L_{\rm eff}$, fall on the RN curve computed at continuous $L$.

\subsection{Eikonal limit}
For $\ell\gg1$ both potentials approach $\ell^2U$, $U=f/r^2$, whose maximum is the photon sphere and $\lambda=\sqrt{-U''_{r_*}/(2U)}$ at $\rph$. The first-order WKB formula \cite{SchutzWill1985} then gives
\begin{equation}
\omega=\Omega_c\left(\ell+\tfrac12\right)-i\left(n+\tfrac12\right)\lambda+\mathcal O(\ell^{-1}),
\label{eq:eikonal}
\end{equation}
which in closed form reads
\begin{equation}
m\,\omega_{\rm II}=\frac{\sqrt{x_c-\nu}}{x_c^2}\left(\ell+\tfrac12\right)-\frac{i\left(n+\tfrac12\right)}{\sqrt{\Ceff}}\frac{\sqrt{(x_c-\nu)(3x_c-4\nu)}}{x_c^3}.
\label{eq:eikclosed}
\end{equation}
The oscillation frequency is universal at leading order and the damping rate is rescaled by $1/\sqrt{\Ceff}$, consistently with Eq.~(\ref{eq:specmap}) since $\sqrt{L_{\rm eff}}/\sqrt{\Ceff}=\sqrt{\ell(\ell+1)}$. The link between eikonal modes and the light ring is not guaranteed in general \cite{KonoplyaStuchlik2017}, but it holds here because the test-field potentials reduce to $\ell^2 f/r^2$. For the Schwarzschild case with $\ell=3$, $s=0$, Eq.~(\ref{eq:eikonal}) gives $M\omega=0.673575-0.096225i$, against $0.67537-0.09650i$ from the sixth-order WKB--Pad\'e method.

\subsection{Numerical spectra}
Quasinormal frequencies at $\ell=1,2,3$ and $n=0,1$ were computed with the sixth-order WKB formula \cite{IyerWill1987,Konoplya2003} improved by Pad\'e approximants \cite{MatyjasekOpala2017,KonoplyaZhidenkoZinhailo2019}. The WKB series is evaluated through the equivalent Rayleigh--Schr\"odinger expansion of the eigenvalue $\omega^2-V_0$ about the maximum of the potential, generated with the Bender--Wu recursion \cite{BenderWu1969}. The Taylor coefficients of $V(r_*)$ up to twelfth order are obtained by exact power-series operations and the series is summed with the Pad\'e approximant $P_{3/3}$. Tables~\ref{tab:qnm0} and \ref{tab:qnm1} list the results for seven members with $Q=0.5M$. Each value is given with the number of decimals that are correctly rounded and fewer digits are retained where the WKB series converges more slowly, mainly for $\ell=1$, $n=1$. Every tabulated value agrees in all printed digits with a Chebyshev spectral computation of the same modes in ingoing coordinates compactified to $r_+/r\in[0,1]$. Time-domain and direct-scattering checks were made for the members and multipoles listed in the time-domain part of Sect.~\ref{sec:qnm} and in the transmission-coefficient part of Sect.~\ref{sec:gbf}. The properties of the members are collected in Table~\ref{tab:members}.

\begin{table}[H]
\centering
\caption{Members used in the numerical work ($M=1$, $Q=0.5$, Convention~I), namely canonical parameters, outer horizon, Hawking temperature, photon sphere, critical impact parameter, light-ring frequency, Lyapunov exponent and their ratio. All members have $Q_{\rm LR}=-1$ and $W=0$ except for Schwarzschild ($W=-1$).}
\label{tab:members}
\setlength{\tabcolsep}{3pt}
\begin{ruledtabular}
\begin{tabular}{lcccccccccc}
Member & $\nu$ & $\Ceff$ & $m$ & $r_+$ & $T_{\rm I}$ & $\rph$ & $b_c$ & $\Omega_c$ & $\lambda$ & $\Omega_c/\lambda$\\
\hline
Schwarzschild & 0 & 1 & 1 & 2.0000 & 0.03979 & 3.0000 & 5.1962 & 0.19245 & 0.19245 & 1.0000\\
RN & 0.25 & 1 & 1 & 1.8660 & 0.03958 & 2.8229 & 4.9679 & 0.20129 & 0.19487 & 1.0329\\
KR, $\ell=0.2$ & 0.48828 & 0.8 & 0.8 & 1.3723 & 0.06046 & 2.1028 & 3.3792 & 0.29593 & 0.30658 & 0.9652\\
KR, $\ell=-0.2$ & 0.14468 & 1.2 & 1.2 & 2.3098 & 0.02759 & 3.4803 & 6.6609 & 0.15013 & 0.13467 & 1.1148\\
Bumblebee, $\ell=0.2$ & 0.22917 & 1.2 & 1 & 1.8780 & 0.03617 & 2.8385 & 4.9879 & 0.20048 & 0.17774 & 1.1280\\
Bumblebee, $\ell=-0.2$ & 0.28125 & 0.8 & 1 & 1.8478 & 0.04418 & 2.7990 & 4.9375 & 0.20253 & 0.21816 & 0.9284\\
ModMax, $\gamma=1$ & 0.09197 & 1 & 1 & 1.9529 & 0.03977 & 2.9374 & 5.1150 & 0.19550 & 0.19341 & 1.0108\\
\end{tabular}
\end{ruledtabular}
\end{table}

\begin{table}[H]
\centering
\caption{Quasinormal frequencies $M\omega$ of the massless scalar field ($s=0$), sixth-order WKB with Pad\'e approximants, Convention~I, $Q=0.5M$.}
\label{tab:qnm0}
\begin{ruledtabular}
\begin{tabular}{llccc}
Member & $n$ & $\ell=1$ & $\ell=2$ & $\ell=3$\\
\hline
Schwarzschild & 0 & $0.2929-0.0977i$ & $0.48364-0.09676i$ & $0.67537-0.09650i$\\
 & 1 & $0.264-0.306i$ & $0.464-0.296i$ & $0.6607-0.2923i$\\
RN & 0 & $0.30656-0.09880i$ & $0.50597-0.09794i$ & $0.70647-0.09770i$\\
 & 1 & $0.280-0.309i$ & $0.4873-0.2988i$ & $0.6926-0.2957i$\\
KR, $\ell=0.2$ & 0 & $0.4587-0.1556i$ & $0.74869-0.15418i$ & $1.04208-0.15375i$\\
 & 1 & $0.418-0.487i$ & $0.719-0.471i$ & $1.0201-0.4658i$\\
KR, $\ell=-0.2$ & 0 & $0.22595-0.06817i$ & $0.37575-0.06764i$ & $0.52575-0.06749i$\\
 & 1 & $0.208-0.212i$ & $0.363-0.206i$ & $0.51665-0.20404i$\\
Bumblebee, $\ell=0.2$ & 0 & $0.30178-0.08994i$ & $0.50181-0.08926i$ & $0.70211-0.08907i$\\
 & 1 & $0.278-0.280i$ & $0.4859-0.2717i$ & $0.69040-0.26922i$\\
Bumblebee, $\ell=-0.2$ & 0 & $0.3138-0.1109i$ & $0.51230-0.10977i$ & $0.71312-0.10944i$\\
 & 1 & $0.282-0.349i$ & $0.490-0.336i$ & $0.6962-0.3319i$\\
ModMax, $\gamma=1$ & 0 & $0.29764-0.09812i$ & $0.49135-0.09723i$ & $0.68610-0.09697i$\\
 & 1 & $0.27-0.31i$ & $0.4719-0.2969i$ & $0.67168-0.29365i$\\
\end{tabular}
\end{ruledtabular}
\end{table}

\begin{table}[H]
\centering
\caption{As Table~\ref{tab:qnm0} for the axial test Maxwell field ($s=1$).}
\label{tab:qnm1}
\begin{ruledtabular}
\begin{tabular}{llccc}
Member & $n$ & $\ell=1$ & $\ell=2$ & $\ell=3$\\
\hline
Schwarzschild & 0 & $0.2483-0.0925i$ & $0.4576-0.0950i$ & $0.65690-0.09562i$\\
 & 1 & $0.21-0.29i$ & $0.4365-0.2907i$ & $0.64174-0.28973i$\\
RN & 0 & $0.2614-0.0939i$ & $0.47960-0.09628i$ & $0.68777-0.09686i$\\
 & 1 & $0.23-0.30i$ & $0.460-0.294i$ & $0.6735-0.2933i$\\
KR, $\ell=0.2$ & 0 & $0.3797-0.1470i$ & $0.7023-0.1512i$ & $1.00916-0.15222i$\\
 & 1 & $0.33-0.47i$ & $0.671-0.463i$ & $0.9864-0.4614i$\\
KR, $\ell=-0.2$ & 0 & $0.19736-0.06526i$ & $0.35910-0.06665i$ & $0.51395-0.06699i$\\
 & 1 & $0.176-0.205i$ & $0.3461-0.2032i$ & $0.50461-0.20259i$\\
Bumblebee, $\ell=0.2$ & 0 & $0.2641-0.0862i$ & $0.47983-0.08798i$ & $0.68654-0.08842i$\\
 & 1 & $0.24-0.27i$ & $0.4631-0.2681i$ & $0.67452-0.26735i$\\
Bumblebee, $\ell=-0.2$ & 0 & $0.2575-0.1042i$ & $0.47935-0.10747i$ & $0.68973-0.10827i$\\
 & 1 & $0.22-0.33i$ & $0.4550-0.3298i$ & $0.6721-0.3286i$\\
ModMax, $\gamma=1$ & 0 & $0.2528-0.0930i$ & $0.4652-0.0955i$ & $0.66755-0.09611i$\\
 & 1 & $0.22-0.30i$ & $0.4445-0.2921i$ & $0.65267-0.29114i$\\
\end{tabular}
\end{ruledtabular}
\end{table}

The tables show the pattern predicted by Eqs.~(\ref{eq:specmap}) and (\ref{eq:eikclosed}). For bumblebee gravity with $\ell=0.2$ ($\Ceff=1.2$) the scalar $\ell=2$ fundamental mode has $M\omega=0.50181-0.08926i$. In Convention~I and at fixed $Q$, so that $\nu$ differs slightly from its RN value, the real part is $0.8\%$ below the RN value and the damping rate is $8.9\%$ smaller. For $\ell=-0.2$ ($\Ceff=0.8$) the damping rate is $12.1\%$ larger. The comparison at equal $\nu$ is made in Sect.~\ref{sec:compare}. In Convention~I the KR frequencies are shifted much more strongly, by $+48\%$ in the real part of the same mode for $\ell=0.2$ and most of this shift reflects the change of units through $A$ and $m$.

\begin{figure}[H]
\centering
\subfloat[]{{\includegraphics[height=2 in, width=3 in]{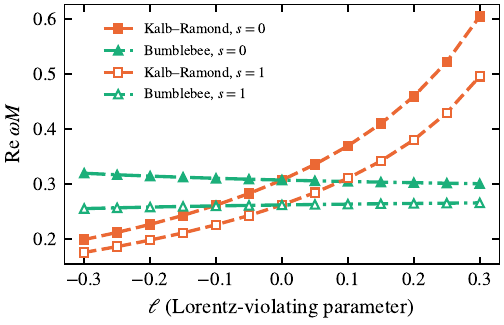}}}
\qquad
\subfloat[]{{\includegraphics[height=2 in, width=3 in]{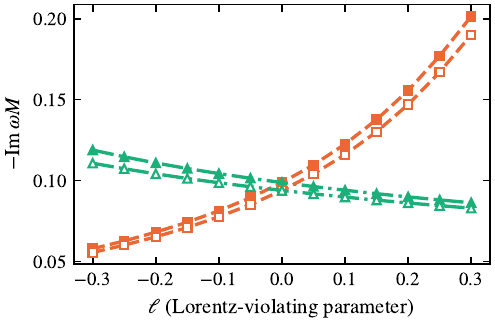}}}
\qquad
\subfloat[]{{\includegraphics[height=2 in, width=3 in]{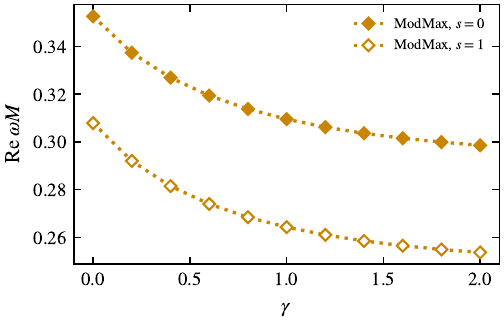}}}
\qquad
\subfloat[]{{\includegraphics[height=2 in, width=3 in]{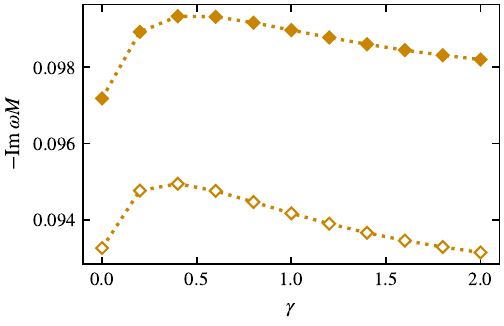}}}
\caption{Fundamental $\ell=1$ quasinormal frequencies (Convention~I) for $s=0$ (filled markers) and $s=1$ (open markers). Panels (a, b) show KR and bumblebee black holes with $Q=0.5M$ against $\ell$ and panels (c, d) ModMax black holes with $Q=0.9M$ against $\gamma$.}
\label{fig:scans}
\end{figure}

The dependence on the theory parameters is shown in Fig.~\ref{fig:scans} for the fundamental $\ell=1$ modes. For bumblebee gravity the real part is nearly constant while the damping rate decreases with $\ell$, as expected from $\lambda\propto(1+\ell)^{-1/2}$. For KR both parts increase with $\ell$. For ModMax both parts approach their uncharged values as $\gamma$ grows, because the effective charge $e^{-\gamma/2}Q$ decreases. The damping rate of the $\ell=1$ modes is non-monotonic, as for RN as a function of $Q$.

\subsection{Time-domain profiles}\label{sec:td}
\begin{figure}[H]
\centering
\subfloat[]{{\includegraphics[height=2 in, width=3 in]{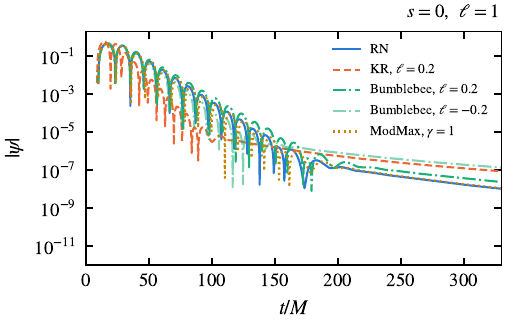}}}
\qquad
\subfloat[]{{\includegraphics[height=2 in, width=3 in]{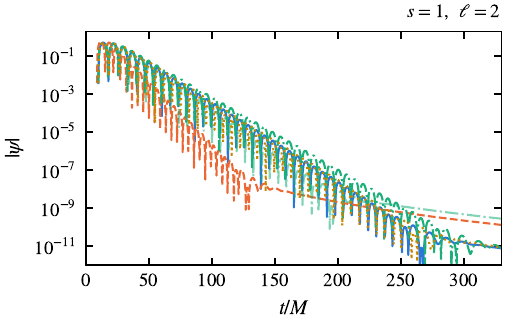}}}
\caption{Time-domain profiles $|\psi(t)|$ (Convention~I, $Q=0.5M$) for (a) $s=0$, $\ell=1$ and (b) $s=1$, $\ell=2$.}
\label{fig:td}
\end{figure}

Time-domain profiles were obtained by characteristic integration of the wave equation in null coordinates \cite{GPP1994}, with a Gaussian pulse as initial data and the dominant frequencies were extracted with the matrix-pencil (Prony-type) method \cite{HuaSarkar1990}. The scheme $\psi_N=\psi_W+\psi_E-\psi_S-\frac{h^2}{8}V(r_{*S})(\psi_W+\psi_E)$ is applied in the null coordinates $u=t-r_*$, $v=t+r_*$ on a grid of step $h=0.05M$ covering $0\le u,v\le400M$, with a Gaussian of width $3M$ on $u=0$. The frequencies are fitted in the window in which the envelope decreases from $3\times10^{-3}$ to $10^{-6}$ of its maximum. Profiles were computed for the RN, KR ($\ell=0.2$), bumblebee ($\ell=\pm0.2$) and ModMax ($\gamma=1$) members of Table~\ref{tab:members}, for $(s,\ell)=(0,1)$ and $(1,2)$. Figure~\ref{fig:td} shows the signals at a fixed radius outside the potential peak. After the initial burst, every profile is dominated by the fundamental mode, followed by a power-law tail. The ringing lasts longest for $\Ceff>1$ (bumblebee, $\ell=0.2$) and shortest for $\Ceff<1$, in agreement with the dependence of $\lambda$ on $\Ceff$. No growing modes appear in any of the computed profiles.

\section{Grey-body factors and the QNM--grey-body correspondence}\label{sec:gbf}
We compute the grey-body factors of the class, test the Konoplya--Zhidenko correspondence against them and examine how its accuracy depends on $\Ceff$ and on the approach to extremality.

\subsection{Transmission coefficients}\label{sec:transm}
For a wave incident from infinity, $\psi\sim e^{-i\omega r_*}+Re^{i\omega r_*}$ as $r_*\to\infty$ and $\psi\sim Te^{-i\omega r_*}$ as $r_*\to-\infty$, with $|R|^2+|T|^2=1$. The grey-body factor is $\Gamma_\ell(\Omega)=|T|^2$ at real frequency $\Omega$. Within the WKB approach \cite{IyerWill1987,KonoplyaZhidenkoZinhailo2019},
\begin{equation}
\Gamma_\ell=\frac{1}{1+e^{2\pi i\mathcal K}},\qquad
\mathcal K-i\,\frac{\Omega^2-V_0}{\sqrt{-2V_0''}}-\sum_{j=2}^{6}\Lambda_j(\mathcal K)=0,
\label{eq:wkbgbf}
\end{equation}
where $V_0$ is the height of the barrier and the derivatives are taken with respect to $r_*$. The spectral map implies $\Gamma_\ell(\Omega)=\Gamma^{\rm RN}_{L_{\rm eff}}(\sqrt{\Ceff}\,\Omega)$ in Convention~II. Grey-body factors were computed both with the sixth-order formula (\ref{eq:wkbgbf}) and by direct numerical integration of the scattering problem and the latter are used as reference values. The direct integration uses the variable $\log(r/r_+-1)$, which removes the stiffness at the horizon. It starts at $r=r_+(1+10^{-9})$ with $\psi=e^{-i\Omega r_*}$ and ends at $r=4000M$, where the solution is split into incident and reflected waves with the local wavenumber $\sqrt{\Omega^2-V}$. It was carried out for all seven members of Table~\ref{tab:members} with $s=0,1$ and $\ell=1,2$ and for the canonical members of Fig.~\ref{fig:corr}(c). The modes $\omega_0$ and $\omega_1$ needed below are taken from the Chebyshev computation.

\subsection{The correspondence}
Konoplya and Zhidenko showed that \cite{KonoplyaZhidenko2024}
\begin{equation}
-i\mathcal K=-\frac{\Omega^2-{\rm Re}(\omega_0)^2}{4\,{\rm Re}(\omega_0)\,{\rm Im}(\omega_0)}+\Delta_1+\Delta_2+\Delta_f+\mathcal O(\ell^{-3}),
\label{eq:corr}
\end{equation}
where $\omega_0$ and $\omega_1$ are the fundamental mode and first overtone and the corrections $\Delta_{1,2,f}$ depend on them (Eqs.~(4.2)--(4.5) of Ref.~\cite{KonoplyaZhidenko2024}). The leading term alone gives their Eq.~(3.5). Inserting the eikonal mode $\omega_0=\Omega_c\bar\ell-i\lambda/2$, $\bar\ell=\ell+\frac12$, gives the closed-form prediction for the class,
\begin{equation}
\Gamma_\ell(\Omega)\simeq\left[1+\exp\left(\pi\,\frac{\Omega_c^2\bar\ell^{\,2}-\Omega^2}{\Omega_c\bar\ell\,\lambda}\right)\right]^{-1}.
\label{eq:gbfeik}
\end{equation}
The midpoint $\Gamma=1/2$ sits at $\Omega=\Omega_c\bar\ell$, which is universal, while the width of the transition is proportional to $\lambda$ and therefore to $\Ceff^{-1/2}$. A consequence of the spectral map is that the accuracy of the correspondence for a member at multipole $\ell$ coincides with its accuracy for RN at $L_{\rm eff}=\Ceff\ell(\ell+1)$. Since the correspondence improves as the multipole grows, it should be slightly less accurate for $\Ceff<1$ and slightly more accurate for $\Ceff>1$.

\subsection{Results}
\begin{figure}[H]
\centering
\subfloat[]{{\includegraphics[height=2 in, width=3 in]{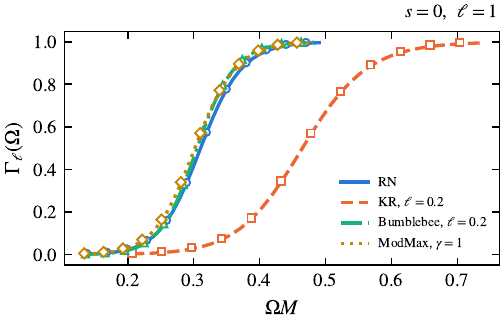}}}
\qquad
\subfloat[]{{\includegraphics[height=2 in, width=3 in]{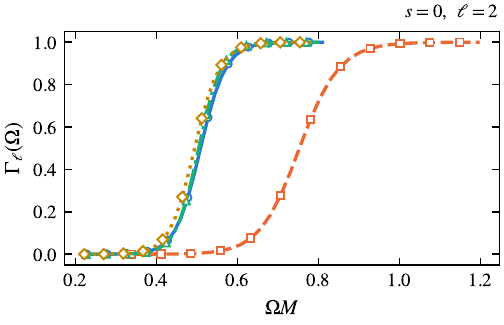}}}
\qquad
\subfloat[]{{\includegraphics[height=2 in, width=3 in]{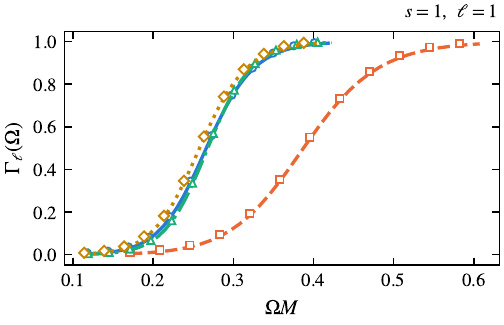}}}
\qquad
\subfloat[]{{\includegraphics[height=2 in, width=3 in]{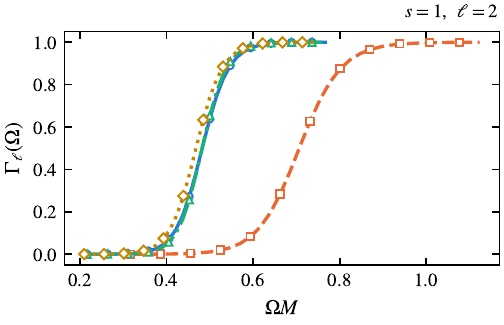}}}
\caption{Grey-body factors (Convention~I, $Q=0.5M$). Lines show the direct integration of the scattering problem and open markers the QNM--grey-body correspondence (\ref{eq:corr}) with overtone corrections.}
\label{fig:gbf}
\end{figure}

Figure~\ref{fig:gbf} shows the grey-body factors of four members for $s=0,1$ and $\ell=1,2$, together with the correspondence (\ref{eq:corr}) including the overtone corrections. The curves of RN, ModMax and bumblebee gravity are close in Convention~I, while the KR curves are displaced to higher frequencies by the change of units. Table~\ref{tab:gbferr} lists the maximal absolute error of the correspondence over the frequency range $0.45\le\Omega/{\rm Re}\,\omega_0\le1.6$. With the leading term alone the error is between $2.4\times10^{-2}$ and $6.0\times10^{-2}$ and the overtone corrections reduce it to between $4.9\times10^{-3}$ and $1.27\times10^{-2}$ at $\ell=1$ and between $1.1\times10^{-3}$ and $2.0\times10^{-3}$ at $\ell=2$. The eikonal closed form (\ref{eq:gbfeik}) is considerably less accurate. Its maximal error is up to $0.11$ ($\ell=1$) and $0.066$ ($\ell=2$) for $s=0$ and close to $0.28$ for $s=1$, $\ell=1$, where the barrier maximum is displaced with respect to the photon sphere and the leading term of Eq.~(\ref{eq:eikonal}) misplaces the midpoint of the transmission curve.

The ordering of the errors confirms the prediction of the spectral map. The two members with $\Ceff=0.8$ (KR with $\ell=0.2$ and bumblebee with $\ell=-0.2$) have the largest errors and the two members with $\Ceff=1.2$ the smallest, with RN and ModMax in between (Fig.~\ref{fig:corr}(a,b)).

\begin{table}[H]
\centering
\caption{Maximal absolute error of the correspondence, $\max_\Omega|\Gamma_{\rm corr}-\Gamma|$, with the leading term only (1st) and with the overtone corrections (corr.), for $s=0$ and $s=1$.}
\label{tab:gbferr}
\begin{ruledtabular}
\begin{tabular}{lcccccc}
 & \multicolumn{2}{c}{$s=0$, $\ell=1$} & \multicolumn{2}{c}{$s=0$, $\ell=2$} & \multicolumn{2}{c}{$s=1$, $\ell=1$}\\
Member & 1st & corr. & 1st & corr. & 1st & corr.\\
\hline
Schwarzschild & 0.0463 & 0.0069 & 0.0273 & 0.0015 & 0.0556 & 0.0102\\
RN & 0.0439 & 0.0061 & 0.0259 & 0.0013 & 0.0524 & 0.0090\\
KR, $\ell=0.2$ & 0.0453 & 0.0070 & 0.0270 & 0.0016 & 0.0560 & 0.0109\\
KR, $\ell=-0.2$ & 0.0413 & 0.0051 & 0.0242 & 0.0011 & 0.0480 & 0.0070\\
BB, $\ell=0.2$ & 0.0405 & 0.0049 & 0.0238 & 0.0011 & 0.0470 & 0.0067\\
BB, $\ell=-0.2$ & 0.0483 & 0.0080 & 0.0288 & 0.0018 & 0.0602 & 0.0127\\
ModMax, $\gamma=1$ & 0.0455 & 0.0066 & 0.0268 & 0.0014 & 0.0545 & 0.0098\\
\end{tabular}
\end{ruledtabular}
\end{table}

\subsection{Approach to extremality}
\begin{figure}[H]
\centering
\subfloat[]{{\includegraphics[height=2 in, width=3 in]{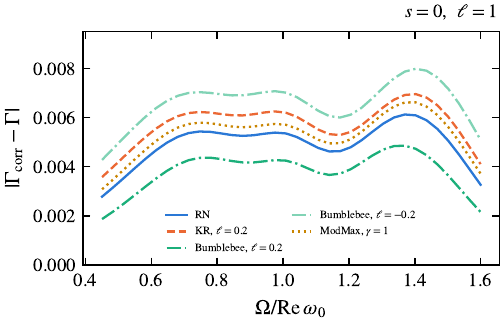}}}
\qquad
\subfloat[]{{\includegraphics[height=2 in, width=3 in]{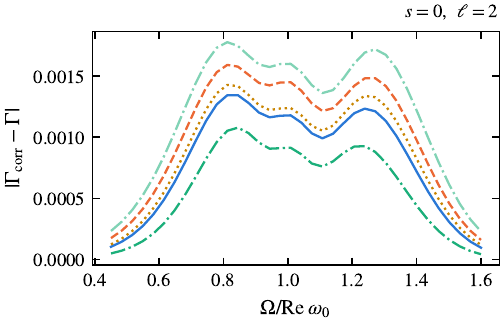}}}
\qquad
\subfloat[]{{\includegraphics[height=2 in, width=3 in]{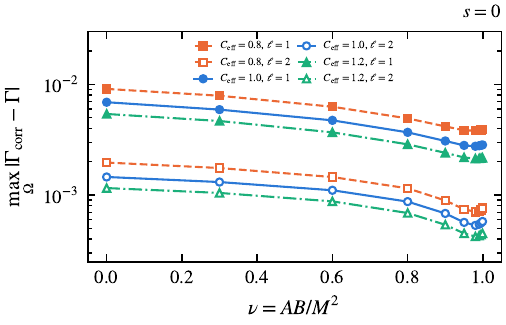}}}
\caption{Absolute error of the QNM--grey-body correspondence with overtone corrections. (a, b) Error as a function of frequency for $s=0$, $\ell=1,2$ and five members with $Q=0.5M$. (c) Maximal error against $\nu$ for canonical members with $\Ceff=0.8$, $1$, $1.2$ (filled markers for $\ell=1$ and open markers for $\ell=2$).}
\label{fig:corr}
\end{figure}

To examine question (d) near extremality, we evaluated the correspondence for canonical members with $\Ceff\in\{0.8,1,1.2\}$ and $\nu$ up to $0.999$ (Fig.~\ref{fig:corr}(c)). The error decreases as $\nu$ grows from zero, reaches a minimum near $\nu\approx0.98$ and increases only slightly beyond it. For $\Ceff=1$, $s=0$ and $\ell=1$ the maximal error with overtone corrections is $6.9\times10^{-3}$ at $\nu=0$, $2.76\times10^{-3}$ at $\nu=0.98$ and $2.84\times10^{-3}$ at $\nu=0.999$. For $\ell=2$ the corresponding values are $1.46\times10^{-3}$, $5.3\times10^{-4}$ and $5.8\times10^{-4}$. At every $\nu$ the error decreases monotonically with $\Ceff$ and from $\Ceff=0.8$ to $\Ceff=1.2$ it drops by a factor between $1.65$ and $1.80$ for $s=0$ and between $1.94$ and $1.98$ for $s=1$, $\ell=1$. Within the range studied, the correspondence therefore does not fail near extremality. Its accuracy is controlled by the effective multipole $\Ceff\ell(\ell+1)$ and only weakly by $\nu$. The reason is that the QNMs of the near-extremal members remain regular functions of $\nu$, because the barrier, which determines both the modes and the transmission, stays smooth as the two horizons merge.

\section{Comparison across theories}\label{sec:compare}
\begin{figure}[H]
\centering
\subfloat{{\includegraphics[width=6.2 in]{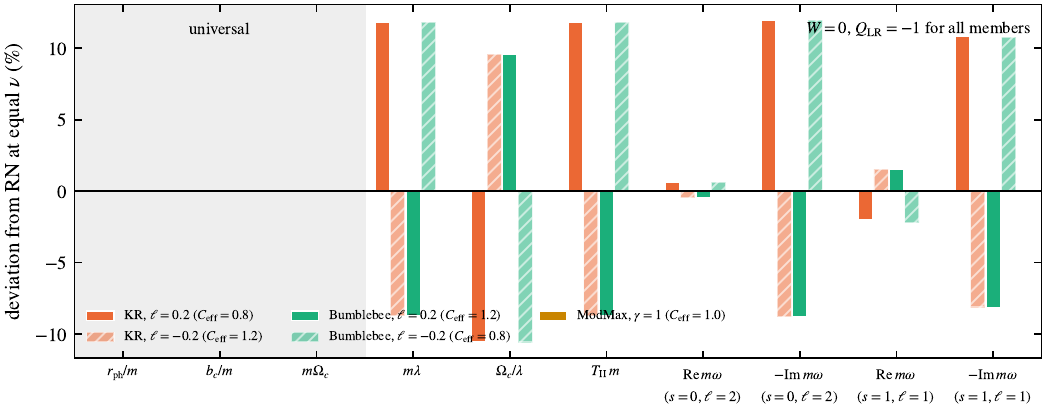}}}
\caption{Deviation of each member from the RN black hole with the same $\nu$, in units of $m$ and in Convention~II. The shaded group (photon-sphere radius, critical impact parameter, light-ring frequency) is universal and the remaining quantities depend on $\Ceff$. Hatched bars correspond to negative $\ell$.}
\label{fig:summary}
\end{figure}

The comparisons in the preceding sections were made at fixed $M$ and $Q$ in Convention~I, where the differences between theories mix three effects, namely the change of $\nu$, the change of units through $A$ and $m$ and the change of $\Ceff$. To isolate the physical content we compare each member with the RN black hole of the same $\nu$, in units of $m$ and in Convention~II. Figure~\ref{fig:summary} shows the result.

The photon-sphere radius, the critical impact parameter and the light-ring frequency do not change at all, in agreement with Eqs.~(\ref{eq:rph}) and (\ref{eq:Omega}). Together with the topological numbers $W=0$ and $Q_{\rm LR}=-1$, these are the universal properties of the class. The Lyapunov exponent and the Hawking temperature $T_{\rm II}$ change by exactly $\Ceff^{-1/2}-1$, that is, by $+11.80\%$ for $\Ceff=0.8$ and by $-8.71\%$ for $\Ceff=1.2$ and the ratio $\Omega_c/\lambda$ changes by $-10.56\%$ and $+9.54\%$. The damping rates of the fundamental modes follow the Lyapunov exponent closely ($+11.9\%$ and $-8.8\%$ for $s=0$, $\ell=2$), while the real parts change by less than $1\%$ for $s=0$, $\ell=2$ and by at most $2.2\%$ for $s=1$, $\ell=1$, where finite-multipole corrections to Eq.~(\ref{eq:eikclosed}) are largest.

The figure also displays the two degeneracies of the class. The ModMax bars vanish identically, because $\Ceff=1$. Once $\nu$ is fixed, no metric observable distinguishes a ModMax black hole from an RN one. The KR black hole with $\ell=0.2$ and the bumblebee black hole with $\ell=-0.2$ have $\Ceff=0.8$ and produce the same deviations and the same holds for KR with $\ell=-0.2$ and bumblebee with $\ell=0.2$. This is Eq.~(\ref{eq:degeneracy}) at work. Scalar fields, null geodesics of the metric and axial electromagnetic perturbations can measure $\Ceff$, but they cannot tell whether it comes from a KR or a bumblebee background.

These results have a simple observational reading. The shadow defined by the null geodesics of the metric and the real part of the eikonal ringdown frequency both measure $m$ and $\nu$ through Eqs.~(\ref{eq:rph}) and (\ref{eq:Omega}) and the relation $\Omega_c b_c=1$ holds for every member. The damping rate supplies the additional combination $\sqrt{\Ceff}\,\Omega_c/\lambda$ of Eq.~(\ref{eq:ratio}). Since $\Omega_c/\lambda$ also depends on $\nu$, a measurement of $\Ceff$ requires an independent determination of $\nu$, for instance from the finite-$\ell$ structure of the spectrum or from the overtones. The degeneracy between KR and bumblebee black holes cannot be lifted by probes that couple only to the metric. It can be broken by the polar electromagnetic sector of KR gravity, which feels the background KR field and by perturbations that involve the field equations of each theory, such as the coupled gravito-electromagnetic modes of Refs.~\cite{GuGuoLiu2026,Li2026BB}. Likewise, ModMax and RN black holes with the same $\nu$ differ in the propagation of the second photon polarization, which follows an effective metric with a second photon sphere and shadow \cite{GuzmanHerrera2024}.

\section{Conclusions}\label{sec:concl}
We have treated the charged black holes of Kalb--Ramond gravity, bumblebee gravity and ModMax electrodynamics, together with the RN solution, as members of one class with $f=A-2M/r+B/r^2$ and $g_{tt}g_{rr}=-C$. A rescaling of time reduces every member to a canonical metric fixed by $m=M/A$, $\nu=AB/M^2$ and $\Ceff=C/A$, where $\Ceff$ measures a solid-angle defect at infinity and cannot be removed by any coordinate change. The answers to the four questions posed in the Introduction are as follows.

(a) Yes. The thermodynamic topological number is $W=0$ for every charged member and $W=-1$ for the uncharged one. Each winding number equals the sign of the heat capacity and in the variables $r_+/r_D$ and $\tau/\tau_c$ all zero curves collapse onto the single curve $2x^3/(3x^2-1)$. The result holds for every normalization of the energy and entropy compatible with the first law, a point that matters because for $C\neq1$ the first law with the area law fails and the literature uses different normalizations.

(b) Yes. The light ring has topological charge $-1$ and its location, the critical impact parameter and the light-ring frequency depend on $\nu$ alone in units of $m$.

(c) Yes. Quasinormal modes and grey-body factors carry $\Ceff$, which topology cannot see. For test fields this dependence is exact and simple, since the spectrum of any member is the RN spectrum at the non-integer multipole $\Ceff\ell(\ell+1)$ divided by $\sqrt{\Ceff}$. At equal $\nu$ the Lyapunov exponent, the damping rates and the Hawking temperature shift by $\Ceff^{-1/2}-1$, i.e.\ by $+11.8\%$ for $\Ceff=0.8$ and $-8.7\%$ for $\Ceff=1.2$, while the oscillation frequencies change by at most $2.2\%$ in the cases studied. The ModMax black hole is geometrically identical to RN and KR and bumblebee black holes with opposite Lorentz-violating parameters and related masses and charges, Eq.~(\ref{eq:degeneracy}), are degenerate for scalar fields, null geodesics of the metric and axial electromagnetic test fields.

(d) The correspondence holds across the whole class. With overtone corrections its maximal error is below $1.3\times10^{-2}$ at $\ell=1$ and below $2.1\times10^{-3}$ at $\ell=2$. The error is ordered by the effective multipole $\Ceff\ell(\ell+1)$, as the spectral map predicts and it does not deteriorate as the black hole approaches extremality, up to $\nu=0.999$.

\subsection*{Declaration of competing interest}

The authors declare no conflict of interest.

\subsection*{Data Availability Statement}

All data created in the development of this article are reported in the article itself; no additional data were generated or analysed.

\subsection*{ORCID iDs}

M. Rizwan: https://orcid.org/0009-0003-7466-1039

\subsection*{CRediT authorship contribution statement}

SA: Conceptualization, Methodology, Formal analysis, Investigation, Writing -- review \& editing. MA: Validation, Investigation, Writing -- review \& editing. MR: Conceptualization, Methodology, Software, Formal analysis, Investigation, Visualization, Writing -- original draft.
YJ: Supervision, Validation, Writing -- review \& editing.
HA: Investigation, Validation, Writing -- review \& editing.
\bibliography{lvbh_refs}

@article{Reissner1916,
  author = {Reissner, H.},
  title = {{\"U}ber die {E}igengravitation des elektrischen {F}eldes nach der {E}insteinschen {T}heorie},
  journal = {Ann. Phys.},
  volume = {355},
  pages = {106--120},
  year = {1916},
  doi = {10.1002/andp.19163550905}
}

@article{Nordstrom1918,
  author = {Nordstr{\"o}m, G.},
  title = {On the energy of the gravitation field in {E}instein's theory},
  journal = {Proc. Kon. Ned. Akad. Wet.},
  volume = {20},
  pages = {1238--1245},
  year = {1918}
}

@article{KosteleckySamuel1989,
  author = {Kosteleck{\'y}, V. A. and Samuel, S.},
  title = {Spontaneous breaking of {L}orentz symmetry in string theory},
  journal = {Phys. Rev. D},
  volume = {39},
  pages = {683},
  year = {1989},
  doi = {10.1103/PhysRevD.39.683}
}

@article{Kostelecky2004,
  author = {Kosteleck{\'y}, V. A.},
  title = {Gravity, {L}orentz violation, and the standard model},
  journal = {Phys. Rev. D},
  volume = {69},
  pages = {105009},
  year = {2004},
  doi = {10.1103/PhysRevD.69.105009}
}

@article{KalbRamond1974,
  author = {Kalb, M. and Ramond, P.},
  title = {Classical direct interstring action},
  journal = {Phys. Rev. D},
  volume = {9},
  pages = {2273},
  year = {1974},
  doi = {10.1103/PhysRevD.9.2273}
}

@article{Altschul2010,
  author = {Altschul, B. and Bailey, Q. G. and Kosteleck{\'y}, V. A.},
  title = {{L}orentz violation with an antisymmetric tensor},
  journal = {Phys. Rev. D},
  volume = {81},
  pages = {065028},
  year = {2010},
  doi = {10.1103/PhysRevD.81.065028}
}

@article{Lessa2020,
  author = {Lessa, L. A. and Silva, J. E. G. and Maluf, R. V. and Almeida, C. A. S.},
  title = {Modified black hole solution with a background {K}alb--{R}amond field},
  journal = {Eur. Phys. J. C},
  volume = {80},
  pages = {335},
  year = {2020},
  doi = {10.1140/epjc/s10052-020-7902-1}
}

@article{Yang2023KR,
  author = {Yang, K. and Chen, Y.-Z. and Duan, Z.-Q. and Zhao, J.-Y.},
  title = {Static and spherically symmetric black holes in gravity with a background {K}alb--{R}amond field},
  journal = {Phys. Rev. D},
  volume = {108},
  pages = {124004},
  year = {2023},
  doi = {10.1103/PhysRevD.108.124004}
}

@article{Duan2024,
  author = {Duan, Z.-Q. and Zhao, J.-Y. and Yang, K.},
  title = {Electrically charged black holes in gravity with a background {K}alb--{R}amond field},
  journal = {Eur. Phys. J. C},
  volume = {84},
  pages = {798},
  year = {2024},
  doi = {10.1140/epjc/s10052-024-13188-5}
}

@article{Casana2018,
  author = {Casana, R. and Cavalcante, A. and Poulis, F. P. and Santos, E. B.},
  title = {Exact {S}chwarzschild-like solution in a bumblebee gravity model},
  journal = {Phys. Rev. D},
  volume = {97},
  pages = {104001},
  year = {2018},
  doi = {10.1103/PhysRevD.97.104001}
}

@article{Liu2025BB,
  author = {Liu, J.-Z. and Guo, W.-D. and Wei, S.-W. and Liu, Y.-X.},
  title = {Charged spherically symmetric and slowly rotating charged black hole solutions in bumblebee gravity},
  journal = {Eur. Phys. J. C},
  volume = {85},
  pages = {145},
  year = {2025},
  doi = {10.1140/epjc/s10052-025-13859-x}
}

@article{Bandos2020,
  author = {Bandos, I. and Lechner, K. and Sorokin, D. and Townsend, P. K.},
  title = {Nonlinear duality-invariant conformal extension of {M}axwell's equations},
  journal = {Phys. Rev. D},
  volume = {102},
  pages = {121703},
  year = {2020},
  doi = {10.1103/PhysRevD.102.121703}
}

@article{FloresAlfonso2021,
  author = {Flores-Alfonso, D. and Gonz{\'a}lez-Morales, B. A. and Linares, R. and Maceda, M.},
  title = {Black holes and gravitational waves sourced by non-linear duality rotation-invariant conformal electromagnetic matter},
  journal = {Phys. Lett. B},
  volume = {812},
  pages = {136011},
  year = {2021},
  doi = {10.1016/j.physletb.2020.136011}
}

@article{WeiLiuMann2022,
  author = {Wei, S.-W. and Liu, Y.-X. and Mann, R. B.},
  title = {Black hole solutions as topological thermodynamic defects},
  journal = {Phys. Rev. Lett.},
  volume = {129},
  pages = {191101},
  year = {2022},
  doi = {10.1103/PhysRevLett.129.191101}
}

@article{CunhaHerdeiro2020,
  author = {Cunha, P. V. P. and Herdeiro, C. A. R.},
  title = {Stationary black holes and light rings},
  journal = {Phys. Rev. Lett.},
  volume = {124},
  pages = {181101},
  year = {2020},
  doi = {10.1103/PhysRevLett.124.181101}
}

@article{Cunha2017,
  author = {Cunha, P. V. P. and Berti, E. and Herdeiro, C. A. R.},
  title = {Light-ring stability for ultracompact objects},
  journal = {Phys. Rev. Lett.},
  volume = {119},
  pages = {251102},
  year = {2017},
  doi = {10.1103/PhysRevLett.119.251102}
}

@article{Wei2020,
  author = {Wei, S.-W.},
  title = {Topological charge and black hole photon spheres},
  journal = {Phys. Rev. D},
  volume = {102},
  pages = {064039},
  year = {2020},
  doi = {10.1103/PhysRevD.102.064039}
}

@article{Cardoso2009,
  author = {Cardoso, V. and Miranda, A. S. and Berti, E. and Witek, H. and Zanchin, V. T.},
  title = {Geodesic stability, {L}yapunov exponents, and quasinormal modes},
  journal = {Phys. Rev. D},
  volume = {79},
  pages = {064016},
  year = {2009},
  doi = {10.1103/PhysRevD.79.064016}
}

@article{KonoplyaStuchlik2017,
  author = {Konoplya, R. A. and Stuchl{\'i}k, Z.},
  title = {Are eikonal quasinormal modes linked to the unstable circular null geodesics?},
  journal = {Phys. Lett. B},
  volume = {771},
  pages = {597--602},
  year = {2017},
  doi = {10.1016/j.physletb.2017.06.015}
}

@article{SchutzWill1985,
  author = {Schutz, B. F. and Will, C. M.},
  title = {Black hole normal modes: a semianalytic approach},
  journal = {Astrophys. J. Lett.},
  volume = {291},
  pages = {L33--L36},
  year = {1985},
  doi = {10.1086/184453}
}

@article{IyerWill1987,
  author = {Iyer, S. and Will, C. M.},
  title = {Black-hole normal modes: a {WKB} approach. {I}. {F}oundations and application of a higher-order {WKB} analysis of potential-barrier scattering},
  journal = {Phys. Rev. D},
  volume = {35},
  pages = {3621},
  year = {1987},
  doi = {10.1103/PhysRevD.35.3621}
}

@article{Konoplya2003,
  author = {Konoplya, R. A.},
  title = {Quasinormal behavior of the {D}-dimensional {S}chwarzschild black hole and higher order {WKB} approach},
  journal = {Phys. Rev. D},
  volume = {68},
  pages = {024018},
  year = {2003},
  doi = {10.1103/PhysRevD.68.024018}
}

@article{MatyjasekOpala2017,
  author = {Matyjasek, J. and Opala, M.},
  title = {Quasinormal modes of black holes. {T}he improved semianalytic approach},
  journal = {Phys. Rev. D},
  volume = {96},
  pages = {024011},
  year = {2017},
  doi = {10.1103/PhysRevD.96.024011}
}

@article{KonoplyaZhidenkoZinhailo2019,
  author = {Konoplya, R. A. and Zhidenko, A. and Zinhailo, A. F.},
  title = {Higher order {WKB} formula for quasinormal modes and grey-body factors: recipes for quick and accurate calculations},
  journal = {Class. Quantum Grav.},
  volume = {36},
  pages = {155002},
  year = {2019},
  doi = {10.1088/1361-6382/ab2e25}
}

@article{BenderWu1969,
  author = {Bender, C. M. and Wu, T. T.},
  title = {Anharmonic oscillator},
  journal = {Phys. Rev.},
  volume = {184},
  pages = {1231},
  year = {1969},
  doi = {10.1103/PhysRev.184.1231}
}

@article{GPP1994,
  author = {Gundlach, C. and Price, R. H. and Pullin, J.},
  title = {Late-time behavior of stellar collapse and explosions. {I}. {L}inearized perturbations},
  journal = {Phys. Rev. D},
  volume = {49},
  pages = {883},
  year = {1994},
  doi = {10.1103/PhysRevD.49.883}
}

@article{HuaSarkar1990,
  author = {Hua, Y. and Sarkar, T. K.},
  title = {Matrix pencil method for estimating parameters of exponentially damped/undamped sinusoids in noise},
  journal = {IEEE Trans. Acoust. Speech Signal Process.},
  volume = {38},
  pages = {814--824},
  year = {1990},
  doi = {10.1109/29.56027}
}

@article{KokkotasSchmidt1999,
  author = {Kokkotas, K. D. and Schmidt, B. G.},
  title = {Quasi-normal modes of stars and black holes},
  journal = {Living Rev. Relativ.},
  volume = {2},
  pages = {2},
  year = {1999},
  doi = {10.12942/lrr-1999-2}
}

@article{Berti2009,
  author = {Berti, E. and Cardoso, V. and Starinets, A. O.},
  title = {Quasinormal modes of black holes and black branes},
  journal = {Class. Quantum Grav.},
  volume = {26},
  pages = {163001},
  year = {2009},
  doi = {10.1088/0264-9381/26/16/163001}
}

@article{KonoplyaZhidenko2011,
  author = {Konoplya, R. A. and Zhidenko, A.},
  title = {Quasinormal modes of black holes: from astrophysics to string theory},
  journal = {Rev. Mod. Phys.},
  volume = {83},
  pages = {793},
  year = {2011},
  doi = {10.1103/RevModPhys.83.793}
}

@article{KonoplyaZhidenko2024,
  author = {Konoplya, R. A. and Zhidenko, A.},
  title = {Correspondence between grey-body factors and quasinormal modes},
  journal = {J. Cosmol. Astropart. Phys.},
  volume = {09},
  pages = {068},
  year = {2024},
  doi = {10.1088/1475-7516/2024/09/068}
}

@article{KonoplyaZhidenko2025,
  author = {Konoplya, R. A. and Zhidenko, A.},
  title = {Correspondence between grey-body factors and quasinormal frequencies for rotating black holes},
  journal = {Phys. Lett. B},
  volume = {861},
  pages = {139288},
  year = {2025},
  doi = {10.1016/j.physletb.2025.139288}
}

@article{Hawking1975,
  author = {Hawking, S. W.},
  title = {Particle creation by black holes},
  journal = {Commun. Math. Phys.},
  volume = {43},
  pages = {199--220},
  year = {1975},
  doi = {10.1007/BF02345020}
}

@article{Bekenstein1973,
  author = {Bekenstein, J. D.},
  title = {Black holes and entropy},
  journal = {Phys. Rev. D},
  volume = {7},
  pages = {2333},
  year = {1973},
  doi = {10.1103/PhysRevD.7.2333}
}

@article{Davies1977,
  author = {Davies, P. C. W.},
  title = {The thermodynamic theory of black holes},
  journal = {Proc. R. Soc. Lond. A},
  volume = {353},
  pages = {499--521},
  year = {1977},
  doi = {10.1098/rspa.1977.0047}
}

@article{Wald1993,
  author = {Wald, R. M.},
  title = {Black hole entropy is the {N}oether charge},
  journal = {Phys. Rev. D},
  volume = {48},
  pages = {R3427},
  year = {1993},
  doi = {10.1103/PhysRevD.48.R3427}
}

@article{BarriolaVilenkin1989,
  author = {Barriola, M. and Vilenkin, A.},
  title = {Gravitational field of a global monopole},
  journal = {Phys. Rev. Lett.},
  volume = {63},
  pages = {341},
  year = {1989},
  doi = {10.1103/PhysRevLett.63.341}
}

@article{LIGO2016,
  author = {{LIGO Scientific Collaboration and Virgo Collaboration}},
  title = {Observation of gravitational waves from a binary black hole merger},
  journal = {Phys. Rev. Lett.},
  volume = {116},
  pages = {061102},
  year = {2016},
  doi = {10.1103/PhysRevLett.116.061102}
}

@article{EHT2019,
  author = {{Event Horizon Telescope Collaboration}},
  title = {First {M87} {E}vent {H}orizon {T}elescope results. {I}. {T}he shadow of the supermassive black hole},
  journal = {Astrophys. J. Lett.},
  volume = {875},
  pages = {L1},
  year = {2019},
  doi = {10.3847/2041-8213/ab0ec7}
}

@article{GuoTanLiu2024,
  author = {Guo, W.-D. and Tan, Q. and Liu, Y.-X.},
  title = {Quasinormal modes and greybody factor of a {L}orentz-violating black hole},
  journal = {J. Cosmol. Astropart. Phys.},
  volume = {07},
  pages = {008},
  year = {2024},
  doi = {10.1088/1475-7516/2024/07/008}
}

@article{GuGuoLiu2026,
  author = {Gu, Y.-T. and Guo, W.-D. and Liu, Y.-X.},
  title = {Quasinormal modes of an electrically charged {K}alb--{R}amond black hole},
  journal = {Chin. Phys. C},
  volume = {50},
  number = {8},
  year = {2026},
  doi = {10.1088/1674-1137/ae6ed3},
  note = {arXiv:2509.23732}
}

@article{Li2026BB,
  author = {Li, B.-R. and Liu, J.-Z. and Guo, W.-D. and Liu, Y.-X.},
  title = {Quasinormal modes of a charged spherically symmetric black hole in bumblebee gravity},
  journal = {Eur. Phys. J. C},
  volume = {86},
  year = {2026},
  doi = {10.1140/epjc/s10052-026-16043-x},
  note = {arXiv:2510.20503}
}

@article{Pantig2022,
  author = {Pantig, R. C. and Mastrototaro, L. and Lambiase, G. and {\"O}vg{\"u}n, A.},
  title = {Shadow, lensing, quasinormal modes, greybody bounds and neutrino propagation by dyonic {M}od{M}ax black holes},
  journal = {Eur. Phys. J. C},
  volume = {82},
  pages = {1155},
  year = {2022},
  doi = {10.1140/epjc/s10052-022-11125-y}
}

@article{Alipour2025,
  author = {Alipour, M. R. and Sekhmani, Y. and Gashti, S. N.},
  title = {Topological thermodynamics and observable signatures of charged black holes in modified gravity},
  journal = {Phys. Dark Univ.},
  volume = {50},
  pages = {102139},
  year = {2025},
  doi = {10.1016/j.dark.2025.102139}
}

@misc{Hosseinifar2024,
  author = {Hosseinifar, F. and Ara{\'u}jo Filho, A. A. and Zhang, M. Y. and Chen, H. and Hassanabadi, H.},
  title = {Shadows, greybody factors, emission rate, topological charge, and phase transitions for a charged black hole with a {K}alb--{R}amond field background},
  year = {2024},
  howpublished = {arXiv:2407.07017 [gr-qc]}
}

@misc{An2024,
  author = {An, Y.-S.},
  title = {Notes on thermodynamics of {S}chwarzschild-like bumblebee black hole},
  year = {2024},
  howpublished = {arXiv:2401.15430 [gr-qc]}
}

@article{Mai2023,
  author = {Mai, Z.-F. and Xu, R. and Liang, D. and Shao, L.},
  title = {Extended thermodynamics of the bumblebee black holes},
  journal = {Phys. Rev. D},
  volume = {108},
  pages = {024004},
  year = {2023},
  doi = {10.1103/PhysRevD.108.024004}
}

@article{GuzmanHerrera2024,
  author = {Guzman-Herrera, E. and Breton, N.},
  title = {Light propagation in the vicinity of the {M}od{M}ax black hole},
  journal = {J. Cosmol. Astropart. Phys.},
  volume = {01},
  pages = {041},
  year = {2024},
  doi = {10.1088/1475-7516/2024/01/041}
}
\bibliographystyle{apsrev4-1}

\end{document}